\documentclass[12pt]{revtex4}
\usepackage{pslatex}
\usepackage[T1]{fontenc}
\usepackage{epsf}

\begin{document}
\title{Benchmark calculations for the ground state of the boron anion
\footnote{Dedicated to the memory of Professor Bogumi{\l} Jeziorski.}
}
\author{Krzysztof Strasburger}
\affiliation{Department of Physical and Quantum Chemistry \\
Faculty of Chemistry \\
Wroc{\l}aw University of Science and Technology \\
Wybrze\.{z}e Wyspia\'{n}skiego 27, 50-370 Wroc{\l}aw, Poland}
\date{\today}

\begin{abstract}
Variational, nonrelativisitic energy, and scalar relativistic corrections
are calculated for the ground state ($^3P_g$) of the boron anion, in the
basis of explicitly correlated Gaussian lobe functions. New upper bound of
$-24.664192$ hartree is found and estimated to be 15 $\mu$hartree above the
variational limit. The electron affinity of the boron atom is obtained,
accurate to few $\mu$hartree as compared to most recent experiment.
\end{abstract}

\maketitle

\section{Introduction}

The electron affinity (EA) of boron atom has been measured precisely to be
279.723(25) meV, in the photodetachment experiment \cite{boron-anion-exp}.
The preceding theoretical studies have been qualified
in that work as ``controversial'', probably due to significant dispersion
of the predictions. With the excess electron quite weakly bound, the electron
density of $B^-$ is diffuse, and this anion appears to be a demanding case
for computational methods of quantum chemistry. The value of EA expressed
in atomic units amounts to about 10 mhartree, meaning that theoretical result
computed with ``chemical accuracy'' of about 1~kcal/mol is burdened with
relative error of almost 10 per cent.
Taking the electron correlation into account is mandatory to obtain positive
EA of boron at all \cite{EA-Clementi}. It was calculated many times, with
Configuration Interaction \cite{B-Schaefer,EA-Sasaki,B-Noro,MBRuiz-Banion},
Multi-Configuration Hartree-Fock \cite{B-MCHF-Sundholm,B-FroeseFischer}
and Dirac-Fock \cite{B-Wijesundra}, coupled-cluster \cite{B-Eliav,EA-Feller},
and explicitly correlated coupled-pair ($r_{12}$-ACPF) \cite{EA-Gdanitz}
methods, often with relativistic effects included.

At this point it is to be noted that direct testing of any theoretical results
against experiments is faulty, if the contribution of the aspects of physical
reality, which are omitted in the physical model underlying the applied method,
to the calculated property, exceeds the error margin of the measurement.
In such situation, perfect agreement of theory and experiment is rather
a manifestation of fortuitous error cancellation that cannot be relied upon
in other cases. Therefore the availability of highest accuracy results
is important not only in the field of interpretation of the experiments
but also for validation of other computational methods and basis sets.
Such benchmark-quality results may be obtained usually only for few-electron
systems, at high computational cost. Until now, the best nonrelativistic
wave function of $B^-$ has been produced in the extensive SCI (selected
configuration interaction) calculation, in which the orbital basis included
Slater-type functions with angular momentum quantum number $l$ up to 20
\cite{Bunge-boron}. At the publication time in year 2010, the results
of that calculation surpassed even those obtained with explicitly correlated
Gaussian (ECG) basis for the boron atom, and still have no counterpart for the
anion.

The ECG functions are the one type of explicitly correlated basis that may
be used in practice for more-than-four-electron systems. The applications
of ECGs for various problems have been reviewed extensively
\cite{EC-RMP-review}. Here it is to be pointed out that despite the inablity
of Gaussian functions to mirror the analytical features of exact wave functions
of Coulombic systems (cusps, long-range behavior), highly accurate results
may be at present obtained with this ansatz, for systems containing up
to six electrons, namely for various states of the carbon atom \cite{C-KS,
ECG-alg,C-ECG}, and harmonium \cite{KS-harm,JCKS-harm56}, with large basis
sets with optimized nonlinear parameters. Such applications are feasible,
as integration of ECGs for the calculation of the Hamiltonian matrix elements
is relatively simple in comparison with other forms of explicitly correlated
functions \cite{KS-harm}.

The present work is aimed at setting new, improved upper bound of the
nonrelativistic energy of the boron anion, and calculate the electron affinity
of the boron atom with the accuracy comparable to the experimental one. To
achieve this goal, the variational ansatz is used, in the form of linear
combination of symmetry-projected explicitly correlated Gaussian lobe functions.
Atomic units are used as natural for quantum-chemical calculations, except
of the electron affinity, which is expressed in eV to keep the text
compatible with literature data.
 
\section{Theory}

The nonrelativistic wave function is obtained in the first step, as
approximate solution of the stationary Schr\"{o}dinger equation with the 
Hamiltonian of n-electron atom
\begin{equation}
\hat{H}=-\frac{\nabla^2_{nuc}}{2m_{nuc}}+\sum_{i=1}^{n}\left(-\frac{\nabla^2_i}{2}
-\frac{Z}{r_i}\right)+\sum_{i>j=1}^{n}\frac{1}{r_{ij}}
\label{hamilt}
\end{equation}

The boron anion is isoelectronic with the carbon atom, therefore its ground
state's wave function is constructed in the same manner \cite{C-KS}. It is a
properly symmetrized linear combination of explicitly correlated Gaussian
lobe functions multiplied by the spin function,
\begin{equation}
\Psi({\bf r}_1,s_1,\ldots,{\bf r}_n,s_n)=\hat{A}\left[\Theta(s_1,\ldots,s_n)\sum_{I=1}^K C_I \hat{P}\chi_I({\bf r}_1,\ldots,{\bf r}_n)\right]
\label{wavefn}
\end{equation}
where
\begin{equation}
\chi_I({\bf r}_1,\ldots,{\bf r}_n)=\exp{\left[-\sum_{i=1}^na_{I,i}({\bf r}_i-{\bf R}_{I,i})^2-\sum_{i>j=1}^nb_{I,ij}r^2_{ij}\right]}.
\label{primit}
\end{equation}
In equation (\ref{wavefn}), $n=6$, the antisymmetrizer $\hat{A}$ ensures sign
change at interchange of two electrons, 
\begin{equation}
\Theta(s_1,\ldots,s_6)=[\alpha(1)\beta(2)-\beta(1)\alpha(2)][\alpha(3)\beta(4)-\beta(3)\alpha(4)]\alpha(5)\alpha(6)
\end{equation}
is the spin function of the triplet state, and $\hat{P}$ is the spatial
symmetry projector. Single spin-pairing scheme common
for all spatial basis functions is sufficient, because the latter are
nonorthogonal. The wave function given by Eq. (\ref{wavefn}) is not the
eigenfunction of the angular momentum square operator, $\hat{L}^2$.
The $\hat{P}$ projector for the $A_2$ representation of the $C_{4v}$ point
group
\begin{equation}
\hat{P}=\hat{E}+\hat{C}^1_4+\hat{C}_2+\hat{C}^3_4-\hat{\sigma}_{v1}-\hat{\sigma}_{v2}-\hat{\sigma}_{d1}-\hat{\sigma}_{d2}
\end{equation}
is used, with all ${\bf R}_{I,i}$ vectors confined to the $xy$-plane.
This projector ensures only approximate angular dependency of the wave
function. The true $^3P_g$ symmetry of the atomic state is effectively
restored with good accuracy, as the nonlinear parameters $a_{I,i}$,
${\bf R}_{I,i}$, and $b_{I,ij}$ are optimized by means of variational energy
minimization. The linear parameters $C_I$ are obtained for given set of
nonlinear parameters, by solution of the matrix eigenvalue problem.

There is the nuclear kinetic energy operator in the Hamitonian (\ref{hamilt}),
so that the isotopic shift effect may be calculated. The basis set
parameters were optimized for fixed (infinite mass) nucleus, and then
single-point calculations carried out for given isotope, in the same
basis. Explicit separation of the center-off-mass motion is not necessary,
as all ${\bf r}_i$ coordinates (and ${\bf R}_{I,i}$ parameters) in the
basis functions are relative to the position of the nucleus. The kinetic
energy operator may be separated ($\hat{T}=\hat{T}_{CM}+\hat{T}_{rel}$),
and for any definition of internal coordinates, $\hat{T}_{CM}\Psi_{rel}=0$,
therefore 
$\hat{T}\chi_I(\{{\bf r}_{rel}\})=\hat{T}_{rel}\chi_I(\{{\bf r}_{rel}\})$
with $\hat{T}$ expressed in the laboratory coordinate frame \cite{BHA-Kutz}.

The relativistic corrections are calculated as
first-order perturbative corrections, with non-relativistic wave functions.
The perturbation is expressed as power series of the fine structure constant
$\alpha=\frac{1}{4\pi\epsilon_0}\frac{e^2}{\hbar c}$, whose value
in atomic units is equal to the reciprocal of the speed of light in vacuum,
$c=137.036$. The leading term of this series is proportional to $\alpha^2$
and consists of the Breit-Pauli corrections. Among them, the spin-independent
(scalar) terms
contribute to the relativistic shift,
\begin{equation}
\hat{H}_{RS}=\hat{H}_{MV}+\hat{H}_{D,en}+\hat{H}_{D,ee}+\hat{H}_{OO}.
\end{equation}
They are, one after the other, the mass-velocity correction
\begin{equation}
\hat{H}_{MV}=-\frac{1}{8c^2}\sum_{i=1}^n\nabla^4_i,
\end{equation}
the electron-nucleus Darwin term
\begin{equation}
\hat{H}_{D,en}=\frac{Z\pi}{2c^2}\sum_{i=1}^n\delta({\bf r}_i),
\end{equation}
and analogous electron-electron one, with added spin-spin Fermi
contact interaction (integrated over spin variables \cite{Davidson-CH2}),
\begin{equation}
\hat{H}_{D,ee}=\frac{\pi}{c^2}\sum_{i>j=1}^n\delta({\bf r}_{ij}),
\end{equation}
and the interaction of magnetic dipoles stemming from orbital motion of the
electrons,
\begin{equation}
\hat{H}_{OO}=\frac{1}{2c^2}\sum_{i>j=1}^n\left(\frac{\nabla_i\cdot\nabla_j}{r_{ij}}+
\frac{{\bf r}_{ij}\cdot[({\bf r}_{ij}\cdot\nabla_i)\nabla_j]}{r_{ij}^3}\right).
\end{equation}
With finite nuclear mass, new terms appear among the relativistic 
corrections. The nuclear mass-velocity term
\begin{equation}
\hat{H}_{MV,n}=-\frac{1}{8m_{nuc}^3c^2}\nabla^4_{nuc},
\end{equation}
is negligible, with third power of the mass in the denominator. For the
boron atom it does not reach $10^{-14}$ hartree \cite{KS-boron}. 
The electron-nucleus contribution to the orbit-orbit magnetic interaction energy
\begin{equation}
\hat{H}_{OO,en}=-\frac{Z}{2m_{nuc}c^2}\sum_{i=1}^n\left(\frac{\nabla_i\cdot\nabla_{nuc}}{r_{ij}}+
\frac{{\bf r}_{i}\cdot[({\bf r}_{i}\cdot\nabla_i)\nabla_{nuc}]}{r_{i}^3}\right)
\end{equation}
is of the order of single $\mu$hartree, and is to be added the relativistic
shift.

The spin-orbit and spin-spin magnetic interactions (responsible for the fine
structure), as well as the QED corrections, that are proportional to higher
powers of $\alpha$, are not considered here.

\section{Results and discussion}

The procedure of construction of non-relativistic wave functions with
increasing basis sets has already been tried out in earlier studies \cite{C-KS,
KS-boron,KSJC-LiH}. Commenced with very small sets of 1, 2, and 3 basis
functions, consecutive sets were built by appending functions optimized
two steps back to their latest set, followed by optimization of all
nonlinear parameters in the new set of functions. The basis set sizes form
then the Narayana's cows sequence \cite{integers}, for which
$K_{M+1}=K_M+K_{M-2}$ ($M$ is the ordinal number). The energies calculated
with the resulting wave functions, starting from $M=11$ are presented in
table \ref{tab-energy}, together with the expectation values of angular
momentum square, interparticle distances, their squares, and Dirac delta
operators -- electron-nucleus, and electron-electron. The slow convergence
of Dirac deltas is often
mentioned as the consequence of incorrect description of tha wave function's
cusps, similar behavior is however observed for observables other
than the energy. Large average interelectronic distance is to be noticed,
reflecting weak binding of the excess electron.

\begin{table}
\caption{The convergence of nonrelativistic energies and selected
observables}
\label{tab-energy}
\begin{tabular}{rcccccccc}
\hline
 $K$ & $E$ & $\langle L^2\rangle$ & $\langle r_{en}\rangle$ & $\langle r^2_{en}\rangle$ & $\langle \delta_{en}\rangle$ & $\langle r_{ee}\rangle$ & $\langle r_{ee}^2\rangle$ & $\langle \delta_{ee}\rangle$ \\ \hline
$^{\infty}B$: 60 & $-24.6407695$ & 2.0001842 & 1.82076 & 5.97433 & 11.49944 & 3.02705 & 12.67583 & 0.25256 \\
   88 & $-24.6495697$ & 2.0001395 & 1.84560 & 6.28706 & 11.61527 & 3.07496 & 13.29535 & 0.24926 \\
  129 & $-24.6548229$ & 2.0001482 & 1.85953 & 6.47487 & 11.70758 & 3.10200 & 13.66764 & 0.24394 \\
  189 & $-24.6583739$ & 2.0001167 & 1.87928 & 6.75339 & 11.71265 & 3.14010 & 14.22112 & 0.24015 \\
  277 & $-24.6606913$ & 2.0000937 & 1.89947 & 7.05373 & 11.77470 & 3.17902 & 14.81885 & 0.23931 \\
  406 & $-24.6621432$ & 2.0000722 & 1.91387 & 7.28344 & 11.82269 & 3.20692 & 15.27631 & 0.23808 \\
  595 & $-24.6630222$ & 2.0000592 & 1.92820 & 7.52650 & 11.84485 & 3.23467 & 15.76104 & 0.23717 \\
  872 & $-24.6635416$ & 2.0000450 & 1.93805 & 7.70869 & 11.87106 & 3.25383 & 16.12420 & 0.23644 \\
 1278 & $-24.6638401$ & 2.0000335 & 1.94581 & 7.86076 & 11.89246 & 3.26891 & 16.42738 & 0.23592 \\
 1873 & $-24.6640123$ & 2.0000226 & 1.95080 & 7.96618 & 11.90036 & 3.27866 & 16.63764 & 0.23549 \\
 2745 & $-24.6641022$ & 2.0000144 & 1.95448 & 8.04926 & 11.91062 & 3.28583 & 16.80340 & 0.23522 \\
 4023 & $-24.6641522$ & 2.0000092 & 1.95678 & 8.10412 & 11.91660 & 3.29033 & 16.91288 & 0.23503 \\
 5896 & $-24.6641792$ & 2.0000048 & 1.95811 & 8.13742 & 11.92082 & 3.29294 & 16.97933 & 0.23494 \\
 8641 & $-24.6641921$ & 2.0000028 & 1.95877 & 8.15440 & 11.92337 & 3.29423 & 17.01323 & 0.23478 \\
\hline
$^{10}B$: 8641 & $-24.6628304$ & --- & 1.95879 & 8.15400 & 11.92137 & 3.29424 & 17.01242 & 0.23475 \\
$^{11}B$: 8641 & $-24.6629537$ & --- & 1.95879 & 8.15404 & 11.92155 & 3.29424 & 17.01250 & 0.23475 \\
\hline
\end{tabular}
\end{table}

\begin{figure}
\caption{Energy vs. $\langle L^2\rangle$ extrapolation}
\label{figel2}
\epsfbox{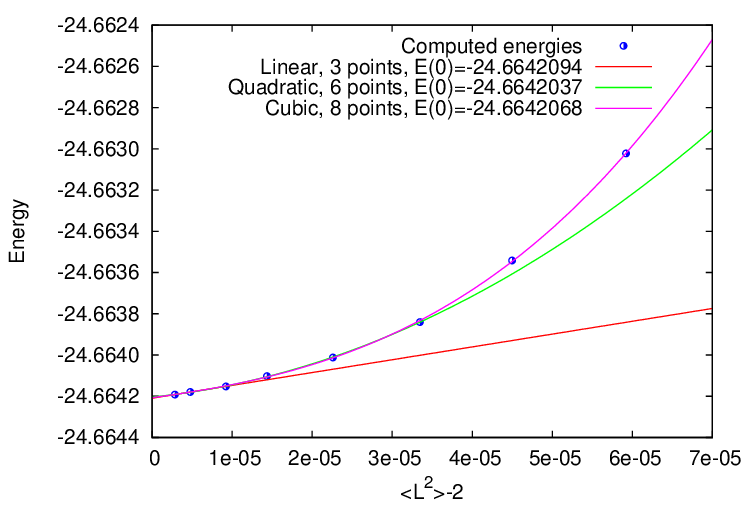}
\end{figure}

The angular momentum square plays special role in this calculation, as its
error seems to be correlated with that of the energy. This observed relation
is a circumstance that opens the avenue to estimate the energy error by
extrapolation of a function fitted to $E(\langle L^2\rangle-2)$ points, to
zero value of $\langle L^2\rangle-2$. Increasing accuracy of
$\langle L^2\rangle$ could be expected, as the angular momentum is related to
the rotational component of the kinetic energy, but there is no theory providing
analytical form of such function. Therefore linear, quadratic, an cubic polynomials
were tried out. They are shown in fig. \ref{figel2}, and the energy value
extrapolated with the cubic function, equal to $-24.664207(3)$ hartree,
is assumed to estimate the nonrelativistic energy limit, with the (arbitrary)
uncertainty assumed to be equal to 3 $\mu$hartree, which is the dispersion
of $E(0)$ taken from the linear and quadratic extrapolations,.

\begin{figure}
\caption{Energy improvements for consecutive basis sets}
\label{figdem}
\epsfbox{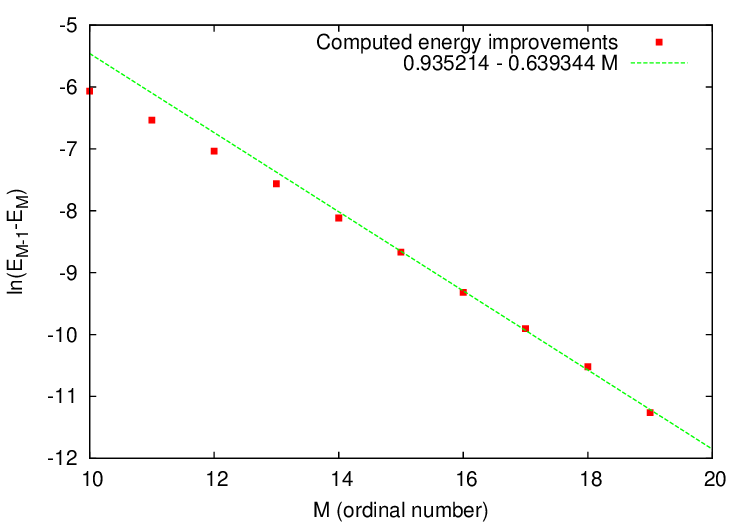}
\end{figure}

Independent but similarly arbitrary extrapolation was carried out on the basis
of the observation made initially for similar calculation of LiH molecule's
energy \cite{KSJC-LiH}, that $\ln{(E_{M-1}-E_{M})}$ is an almost linear function
of the ordinal number $M$. This dependency is not that smooth for the boron
anion, it looks however fulfilled for $M>14$. Fitting the last five points with
linear function drawn in fig. \ref{figdem}, followed by summation of
converging extrapolated contributions, starting with M=20, gives the
estimated energy of $-24.664207$ hartree, consistent with the former
extrapolation based on diminishing errors of the angular momentum square. Both
methods predict the best variational energy (upper bound) to be still about
15~$\mu$hartree above the limit.

The relativistic components (table \ref{tab-rel})
converge at rates comparably slow to other properties other than the
nonrelativistic energy, listed in table \ref{tab-energy}. This is especially
visible for the mass-velocity and electron-nucleus Darwin terms,
prevailing in the relativistic shift.
Fortunately their errors cancel to the point that the $\langle H_{RS}\rangle$
value seems to be stable within one $\mu$hartree for basis sets larger than
406 functions. On the other hand, there is no mechanism to estimate its
error margin. No further steps to improve it
were undertaken as the achieved convergence is anyway better than that
of the nonrelativistic energy. 

\begin{table}
\caption{The convergence of scalar relativistic corrections}
\label{tab-rel}
\begin{center}
\begin{tabular}{rccccc} \hline
$K$ & $\langle H_{MV}\rangle$  & $\langle H_{D,en}\rangle$
 & $\langle H_{D,ee}\rangle$ & $\langle H_{OO}\rangle$
 & $\langle H_{RS}\rangle$ \\ \hline
$^{\infty}B$: 60 & $-0.0356049$ & $0.0288568$ & $-0.0006338$ & $-0.0000501$ & $-0.0074320$ \\
88 & $-0.0359230$ & $0.0291475$ & $-0.0006255$ & $-0.0000503$ & $-0.0074513$ \\
129 & $-0.0361693$ & $0.0293791$ & $-0.0006121$ & $-0.0000512$ & $-0.0074534$ \\
189 & $-0.0361891$ & $0.0293919$ & $-0.0006026$ & $-0.0000517$ & $-0.0074515$ \\
277 & $-0.0363536$ & $0.0295476$ & $-0.0006005$ & $-0.0000516$ & $-0.0074581$ \\
406 & $-0.0364802$ & $0.0296680$ & $-0.0005975$ & $-0.0000517$ & $-0.0074614$ \\
595 & $-0.0365390$ & $0.0297236$ & $-0.0005951$ & $-0.0000517$ & $-0.0074623$ \\
872 & $-0.0366076$ & $0.0297894$ & $-0.0005933$ & $-0.0000517$ & $-0.0074632$ \\
1278 & $-0.0366625$ & $0.0298431$ & $-0.0005920$ & $-0.0000517$ & $-0.0074632$ \\
1873 & $-0.0366829$ & $0.0298629$ & $-0.0005909$ & $-0.0000517$ & $-0.0074627$ \\
2745 & $-0.0367100$ & $0.0298886$ & $-0.0005903$ & $-0.0000517$ & $-0.0074634$ \\
4023 & $-0.0367252$ & $0.0299036$ & $-0.0005898$ & $-0.0000517$ & $-0.0074630$ \\
5896 & $-0.0367359$ & $0.0299142$ & $-0.0005896$ & $-0.0000517$ & $-0.0074629$ \\
8641 & $-0.0367424$ & $0.0299206$ & $-0.0005892$ & $-0.0000517$ & $-0.0074627$ \\
\hline
$^{10}B$: 8641 & $-0.0367342$ & $0.0299156$ & $-0.0005891$ & $-0.0000550^a$ & $-0.0074626$ \\
$^{11}B$: 8641 & $-0.0367350$ & $0.0299161$ & $-0.0005891$ & $-0.0000547^b$ & $-0.0074627$ \\
\hline
\multicolumn{6}{l}{$^a$the sum of $\langle H_{OO,ee}\rangle=-0.00005163$ and $\langle H_{OO,en}\rangle=-0.00000332$} \\
\multicolumn{6}{l}{$^b$the sum of $\langle H_{OO,ee}\rangle=-0.00005164$ and $\langle H_{OO,en}\rangle=-0.00000302$} \\
\end{tabular}
\end{center}
\end{table}

The last considered contribution to the energy stems from the finite nuclear 
masses of two stable isotopes of boron. These masses were assumed to be
18247.4689$m_e$ for $^{10}B$, and 20063.7375 $m_e$ for $^{11}B$.
The nonrelativistic energies and relativistic shift were calculated with the
largest available basis set of 8641 functions. They are given in trailing lines
of tables \ref{tab-energy}, and \ref{tab-rel}.

The present results are compared with selected literature data in table
\ref{tab-comp}. For convenience, the electron affinity of boron
\begin{equation}
EA=E(B,^2P_u)-E(B^-,^3P_g)
\end{equation}
is expressed in meV, with the conversion factor from atomic units
1~hartree=27.2097~eV. The calculation by Froese Fischer et al. is to be
distinguished, as predicting the EA of boron with excellent accuracy,
3 years before the precise experimental data have been published. This
accuracy has been achieved despite the total nonrelativistic energy burdened
with error of 29 mhartree (0.80 eV), which is significantly greater than the
computed EA. The non-variational, explicitly correlated $r_{12}$-ACPF method 
appears to overshoot the variational energy by about 0.15 mhartree, and EA
by 0.8 meV (32~$\mu$hartree). The value of EA calculated with the most accurate
SCI energies \cite{Bunge-boron} is too high as well, but no relativistic
corrections were taken into account there, and they were known to lower EA of
boron by about 1~meV \cite{B-MCHF-Sundholm}.

\begin{table}
\caption{Comparison of the present work with literature data; $l_{max}$ is
the maximal quantum number of angular momentum square, in the orbital basis
for variational methods}.\label{tab-comp}
\begin{tabular}{llc} \\ \hline
Method & Total energy (hartree) & Electron affinity (meV) \\ \hline
CI-SDTQ($l_{max}=5$) \cite{EA-Sasaki} & $-24.6556$ & 150 \\
MCHF ($l_{max}=5$)+corrections \cite{B-FroeseFischer} & $-24.634726$ & 279.5(20)\\
$r_{12}$-ACPF \cite{EA-Gdanitz} & $-24.664354$ & 288.3 \\
SCI ($l_{max=20}$) \cite{Bunge-boron} & $-24.66401395$ & 276.90 \\
SCI (estimated) \cite{Bunge-boron} & $-24.664039(2)$ & 276.91 \\
SCI ($l_{max}=4$) \cite{MBRuiz-Banion} & $-24.65090936$ & 293.20 \\
CCSD(T)+corrections \cite{EA-Feller} & & 279.3 \\
experiment \cite{boron-anion-exp} & & 279.723(25) \\
\multicolumn{3}{l}{present work; B atom data from ref. \cite{KS-boron}} \\
variational & $-24.664192$ & 280.91 \\
extrapolated & $-24.664207(3)$ & 281.30(8) \\
+relativistic &  & 279.85(8) \\
+finite mass ($^{10}B$) &  & 279.96(8) \\
+finite mass ($^{11}B$) &  & 279.95(8) \\
isotopic shift of EA &  & 0.010 (0.084 cm$^{-1}$) \\
\hline
\end{tabular}
\end{table}

Concerning the present result, the variational energy of $B^-$ is significantly
lower than previous estimate of the nonrelativistic limit, and the new
extrapolated limit is set to $-24.664207(3)$ hartree. This extrapolated energy,
combined with $-24.65386890(14)$ hartree for the $^2P_u$ ground state of the
boron atom \cite{KS-boron}, gives the estimate of the nonrelativistic electron
affinity of B, amounting to 281.30(8) meV.
After including the relativistic shifts, EA is lowered to 279.85(8)~meV,
but with finite nuclear masses it increases again to the values that are about
0.2~meV above the experimental result. Combining all results for $^{10}B$
and $^{11}B$ (variational energies, and not the estimated limits) gives
the isotopic shift of EA equal to 0.38~$\mu$hartree (0.010~meV, or
0.084~cm$^{-1}$, larger EA for the light isotope), which is smaller than
the experimental error margin. This effect is almost fully determined by
nonrelativistic energies -- the difference of relativistic shifts
contributes less than 1 nhartree.


\section{Conclusions}

The electron affinity of the boron atom, obtained in all-electron variational
calculation employing the basis of symmetrized explicitly correlated Gaussian
lobe functions, with relativistic shift correction and finite nuclear mass
taken into account, is about 0.14 meV above the best experimental result.
This error expressed in atomic units is about 
5$\mu$hartree, while the measurement's uncertainty is about 1~$\mu$hartree,
therefore further improvement would require a refinement of
the nonrelativistic wave function, and adding missing physical components to
the calculations -- namely the spin-orbit and spin-spin coupling, and possibly
leading order QED corrections as well. The fine structure of the ground state
term spans the range of 8.41~cm$^{-1}$ \cite{boron-anion-exp}, which is about
38$\mu$hartree. The isotopic shift of the electron affinity 
between $^{10}B$ and $^{11}B$ is predicted, but at present it is smaller
than the error range of the most recent experimental data.

Nevertheless, new variational nonrelativistic energy upper bound for the boron
anion is set. It surpasses not only the previous upper bound, stemming from
extensive CI calculation, but also the old estimated limit, by more than 150
$\mu$hartree. New estimate of this limit is 15~$\mu$hartree
below the best variational energy.

\noindent {\bf Acknowledgment}

This research was supported by Wroc{\l}aw University of Science and Technology.
The calculations were carried out in Wroc{\l}aw Center for Networking and
Supercomputing (WCSS, http://wcss.pl), as part of the project 8211104160(K17).

\end{document}